\documentclass{aa} 

\usepackage{graphicx}
\usepackage{cancel}
\usepackage{txfonts}
\usepackage{natbib,twoopt}
\usepackage{gensymb}
\usepackage[breaklinks=true]{hyperref} 
\bibpunct{(}{)}{;}{a}{}{,}             
\makeatletter
  \newcommandtwoopt{\citeads}[3][][]{\href{http://adsabs.harvard.edu/abs/#3}%
    {\def\hyper@linkstart##1##2{}%
     \let\hyper@linkend\@empty\citealp[#1][#2]{#3}}}
  \newcommandtwoopt{\citepads}[3][][]{\href{http://adsabs.harvard.edu/abs/#3}%
    {\def\hyper@linkstart##1##2{}%
     \let\hyper@linkend\@empty\citep[#1][#2]{#3}}}
  \newcommandtwoopt{\citetads}[3][][]{\href{http://adsabs.harvard.edu/abs/#3}%
    {\def\hyper@linkstart##1##2{}%
     \let\hyper@linkend\@empty\citet[#1][#2]{#3}}}
  \newcommandtwoopt{\citeyearads}[3][][]%
    {\href{http://adsabs.harvard.edu/abs/#3}
    {\def\hyper@linkstart##1##2{}%
     \let\hyper@linkend\@empty\citeyear[#1][#2]{#3}}}
\makeatother
\usepackage{xspace}
\usepackage{float}
\usepackage{color} 
\usepackage{ulem}
\usepackage{graphicx}	

\def\etal{et\thinspace al.\thinspace} 

\newcommand{\ie}{i.e.\xspace}
\newcommand{\eg}{e.g.\xspace}

\def\starlight{\textsc{starlight}\xspace}

\newcommand{\msun}{\ifmmode \text{M}_{\odot} \else M$_{\odot}$\fi\xspace}

\newcommand{\Mstar}{\ifmmode M_{\star} \else $M_{\star}$\fi\xspace}
\newcommand{\MBH}{\ifmmode M_{\mathrm{BH}} \else $M_{\mathrm{BH}}$\fi\xspace}
\newcommand{\mdot}{\ifmmode \dot{m} \else \dot{m}\fi\xspace}
\newcommand{\Lrad}{\ifmmode L_\mathrm{1.4} \else $L_\mathrm{1.4}$\fi\xspace}
\newcommand{\Frad}{\ifmmode F_\mathrm{1.4} \else $F_\mathrm{1.4}$\fi\xspace}
\newcommand{\LHa}{\ifmmode L_{\Ha} \else $L_{\Ha}$\fi\xspace}
\newcommand{\Loiii}{\ifmmode L_{\oiii} \else $L_{\oiii}$\fi\xspace}
\newcommand{\Lbol}{\ifmmode L_\mathrm{bol} \else $L_\mathrm{bol}$\fi\xspace}
\newcommand{\Lbolmod}{\ifmmode L_\mathrm{bol}^\mathrm{mod} \else $L_\mathrm{bol}^\mathrm{mod}$\fi\xspace}
\newcommand{\Ledd}{\ifmmode L_\mathrm{Edd} \else $L_\mathrm{Edd}$\fi\xspace}
\newcommand{\Lmech}{\ifmmode L_\mathrm{mech} \else $L_\mathrm{mech}$\fi\xspace} 
\newcommand{\Avneb}{\ifmmode A_{V}^\mathrm{neb} \else $A_{V}^\mathrm{neb}$\fi\xspace} 
\newcommand{\Avstar}{\ifmmode A_{V}^\star \else $A_{V}^\star$\fi\xspace} 
\newcommand{\sigstar}{\ifmmode \sigma_{\star} \else $\sigma_{\star}$\fi\xspace} 

\newcommand{\hii}{\ifmmode \mathrm{H}\,\textsc{ii} \else H~{\sc ii}\fi\xspace}
\newcommand{\heii}{\ifmmode \mathrm{He}\,\textsc{ii} \else He~{\sc ii}\fi\xspace}
\newcommand{\Ha}{\ifmmode \mathrm{H}\alpha \else H$\alpha$\fi\xspace}
\newcommand{\Hb}{\ifmmode \mathrm{H}\beta \else H$\beta$\fi\xspace}
\newcommand{\Heii}{\ifmmode \mathrm{He}\textsc{ii} \else He~{\sc ii}\fi\xspace}
\newcommand{\oiii}{\ifmmode [\mathrm{O}\,\textsc{iii}] \else [O~{\sc iii}]\fi\xspace}
\newcommand{\oii}{\ifmmode [\mathrm{O}\,\textsc{ii}] \else [O~{\sc ii}]\fi\xspace}
\newcommand{\oi}{\ifmmode [\mathrm{O}\,\textsc{i}] \else [O~{\sc i}]\fi\xspace}
\newcommand{\nii}{\ifmmode [\mathrm{N}\,\textsc{ii}] \else [N~{\sc ii}]\fi\xspace}
\newcommand{\sii}{\ifmmode [\mathrm{S}\,\textsc{ii}] \else [S~{\sc ii}]\fi\xspace}

\newcommand{\woiii}{\ifmmode W[\mathrm{O}\,\textsc{iii}] \else $W[\mathrm{O}\,\textsc{iii}]$\fi\xspace}
\newcommand{\wha}{\ifmmode W(\mathrm{H}\alpha) \else $W(\mathrm{H}\alpha)$\fi\xspace}

\titlerunning{Most radio galaxies never become extended}
\authorrunning{N. Vale Asari \etal}

\providecommand{\corrauth}[1]{\thanks{Corresponding author: #1}}
\providecommand{\nolinenumbers}{}

\begin{document} 

   \title{Most radio galaxies never become extended}
   
   \subtitle{}

\author{ N. Vale Asari
        \inst{\ref{krakow}, \ref{ufsc}}\corrauth{natalia@astro.ufsc.br}
        \and
        D. Kozie\l-Wierzbowska
        \inst{\ref{krakow}}\email{dorota.koziel@uj.edu.pl}
        \and
        A. W\'ojtowicz
        \inst{\ref{krakow}}\email{wojtowicz.apd@gmail.com}    
        \and
        G. Stasi\'nska
        \inst{\ref{obspm}}\email{grazyna.stasinska@obspm.fr}
      }
                
\institute{Astronomical Observatory, Jagiellonian University, ul. Orla 171, PL-30244 Krak\'ow, Poland\label{krakow}
           \and           
           Departamento de F\'{\i}sica--CFM, Universidade Federal de Santa Catarina, C.P.\ 5064, 88035-972, Florian\'opolis, SC, Brazil\label{ufsc}
           \and
           LUX, Observatoire de Paris, Universit\'e PSL, Sorbonne Universit\'e, CNRS, 92190 Meudon, France\label{obspm}
           }
           
   \date{Received \dots; accepted \dots}

   \abstract
{Whether there is an evolutionary relation between compact radio sources and extended ones is still an open question.
Here we estimate the proportion of compact radio galaxies whose radio emission eventually extends beyond their host galaxies (and which we qualify as extended).
We compare compact and extended radio sources using a flux- and volume-limited ($z \leq 0.1$) sample of radio sources, all of which have a counterpart  in the Sloan Digital Sky Survey galaxy catalogue. Among different types of radio galaxies, we restrict ourselves to the ones which are optically inactive, as they share similar accretion physics. 
Using the morphological classifications from the ROGUE I and II catalogues and multifrequency data, we divide our sample into active, remnant and restarted radio sources, and retain only active and remnant ones for further analysis.
To estimate the ages of the radio sources, we construct suites of models based on publicly available  semi-analytical theoretical models.
The ratio of the number of extended to that of compact radio sources is $< 1$. Taking into account their lifetimes we conclude that only one compact source out of about 50 becomes extended.
In spite of this, we find no significant differences between the host galaxies of compact and extended radio sources, except for a slightly larger dust attenuation for compacts at low stellar masses.
The proportion of active radio sources decreases with jet ages and radio sizes, which is a further indication that many radio sources do not become extended. At the largest stellar masses, this fraction rises, which may be a hint that many large sources in high-mass galaxies are restarted sources.
From our survival analysis based on the ages of remnant and active sources, we estimate a characteristic age for our local radio galaxy sample of 30 Myr.
}



   \maketitle
   \nolinenumbers
%

\section{Introduction}



The first systematic studies of radio galaxies date back to the early 1950s. 
The revised third Cambridge catalogue of radio sources \citep[3CR;][]{Bennett.1962a} provided a list of 328 sources north of  $\delta = -5\degree$, together with  their flux densities at 178MHz and estimated sizes. It was considered complete down to a flux density of about 10 Jy for point sources. Most of these sources were unresolved but a few had diameters of 10\arcmin or more. However, many of the sources in the 3CR catalogue are \hii regions or supernova remnants \citep{Bennett.1963a} and not radio galaxies, a term first used by \citet{Ginzburg.1961a, Shklovskii.1963a, Struve.1962a} to designate galaxies emitting strong synchrotron radiation. 
\citet{Laing.Riley.Longair.1983a} published a 3CR-derived complete sample containing radio galaxies only, known as 3CRR. Most work on the radio galaxies in the 3CR sample is based on this complete sample.

Systematic studies of the sizes of these radio galaxies, made possible by the improvement in resolution of radio telescopes, uncovered two broad families of radio galaxies: `extended' \citep{MacDonald.Kenderdine.Neville.1968a} and `compact' \citep{Elsmore.Mackay.1969a}. The extended ones most often present two lobes straddling the parent galaxy over hundreds of kiloparsecs. The attribute of compact, on the other hand, was dictated merely by the resolution power of the telescopes used, of about 20\arcsec 
\citep{Elsmore.Mackay.1969a, Longair.MacDonald.1969a}.
A morphological classification of the resolved sources of the 3CR catalogue by \citet{Fanaroff.Riley.1974a} resulted in the definition of two broad classes, now referred to as FR~I (edge-dimmed jets) and FR~II (edge-enhanced jets).

As noted by \citet{Begelman.Blandford.Rees.1984a}, theories on radio galaxies were first developed along two separate paths, one for extended sources \citep[e.g.][]{Longair.Ryle.Scheuer.1973a, Blandford.Rees.1974a} and the other for compact sources \citep[e.g.][]{Rees.1967a,Burbidge.Jones.ODell.1974a}.
There were, however, a few exceptions. \citet{Shklovskii.1963a} was the first to construct a diagram plotting the radio power  of radio galaxies as a function of their projected size in parsecs (later commonly called the $P$--$D$ diagram after \citealp{Baldwin.1982a}, where the $P$ stands for radio power and $D$ for total linear radio size) to investigate the evolution of radio sources from the most compact to the most extended ones known at that time. \citet{Longair.MacDonald.1969a} constructed such a diagram for the 200 galaxies of the 3CR catalogue. This sample, being reasonably complete, allowed for the first time testing theories of the evolution of radio sources by comparing the  distribution of observed radio sources with the predictions from theoretical models. 

\citet{Phillips.Mutel.1982a}, studying the radio structure and spectral index of compact radio galaxies, noted their similarity with extended radio galaxies, which suggested that  the former were young versions of the latter. \citet{Carvalho.1985a} produced an evolution model seeming to confirm this `youth' scenario. Many other studies followed, with the $P$--$D$ diagram being used to confront observations with various models for the evolution of radio sources 
(\citealp{Neeser.etal.1995a, Kaiser.DennettThorpe.Alexander.1997a,  Blundell.Rawlings.Willott.1999a, Manolakou.Kirk.2002a, Shabala.etal.2008a, An.Baan.2012a}
to quote just a few).

But a question arises: do all compact radio galaxies become extended? It has been argued that there is an overabundance of small radio sources, which would invalidate such a scenario (see \eg \citealp{Reynolds.Begelman.1997a} or \citealp{ODea.Baum.1997a}). \citet{vanBreugel.Miley.Heckman.1984a} noted that kiloparsec-scale compact radio galaxies had the same sizes as the narrow-line regions of active galactic nuclei (AGNs) where the dense ambient medium could, at least initially, confine and slow down the growth of radio structures, in a scenario later called the `frustration' scenario \citep{ODea.Baum.Stanghellini.1991a}. On the other hand,  some gigahertz-peaked spectrum (GPS) sources have an extended radio halo, suggesting that the nuclear radio activity is recurrent, the diffuse halo being the relic of previous activity \citep{Baum.etal.1990a, Stanghellini.etal.1993a}. This is sometimes referred to as the `reborn' scenario. These last two scenarios were, however, motivated by the observations of just a few radio galaxies and it is not clear what proportion of compacts follow these paths.

So the question becomes: what proportion of compact radio galaxies end up being extended? 
\citet{Gugliucci.etal.2005a}, considering that the age distribution of CSOs is sharply peaked under 500 yr, suggested that many CSOs die young or are episodic, and only few survive to evolve into FR II sources. This view was shared by \citet{An.Baan.2012a}.
\citet{Shabala.etal.2008a} constructed a sample of radio galaxies with optical counterparts cross-correlating the optical Sloan Digital Sky Survey \citep[SDSS;][]{York.etal.2000a} Data Release 2 with the NRAO VLA Sky Survey \citep[NVSS;][]{Condon.etal.1998a} and First Images of the Radio Sky at Twenty centimeters \citep[FIRST;][]{White.etal.1997a} survey, reaching a flux limit much lower than previous samples. They extracted a flux- and volume-limited sample of 1191 local ($0.03 < z < 0.1$) radio galaxies to address the question of how long a typical galaxy spends in radio active and quiescent states. With such a sample, they could also have addressed the question which interests us in this paper, but they did not.
\citet{Miraghaei.Best.2017a} used a similar sample, extracted from the catalogue of \citet{Best.Heckman.2012a}, which was based on the SDSS Data Release 7 \citep[DR7;][]{Abazajian.etal.2009a}  to address several questions linked to the environment and host galaxy properties of FR~I/FR~II and compact radio sources. In particular, they concluded that, because of the observed differences in the host galaxy parameters of the compact and extended sources, the former cannot simply be young versions of extended radio galaxies or jets seen at small angles. In their view, compact objects must either be short-lived radio sources that disrupted before reaching large sizes, or objects that do not launch large-scale radio jets.

The LOFAR Two-metre Sky Survey \citep[LoTSS;][]{Shimwell.etal.2019a, Shimwell.etal.2022a, Shimwell.etal.2026a}, which provides data for millions of radio sources down to flux levels of less than 1 mJy, will undoubtedly transfigure our understanding of the evolution of radio sources.  Concerning $P$--$D$ diagrams, \citet{Hardcastle.etal.2025a} already produced a tentative one with half a million AGNs, leading for example to the conclusion that jets whose powers are of the order of the Eddington luminosity for a black hole of $10^9$ \msun almost never live more than about 100 Myr.

In the present paper, we use the Radio Sources Associated with Optical Galaxies and Having Unresolved or Extended Morphologies (ROGUE) I and II catalogues (\citealp{KozielWierzbowska.Goyal.Zywucka.2020a}; 2026 to be submitted), which were obtained by cross-correlating the optical SDSS DR7 galaxy catalogues with the radio NVSS and FIRST surveys and contain 24\,797 radio AGNs. 
ROGUE I and II are well suited for the comparison between compact and extended radio sources due to the careful by-eye radio classifications and measurements of radio jet sizes.

In the remainder of this paper we use the qualifier `compact'\footnote{Note that our definition of compact sources is not the same as the one in the ROGUE I catalogue by \citet{KozielWierzbowska.Goyal.Zywucka.2020a}, who tag as C (`compact') objects with point-like single-component radio emission. 
Our compact sample contains very few C objects; most of them are classified in ROGUE I as E (`elongated') meaning elliptical-profile single-component radio emission.} 
for jets which are contained within their parent galaxies, and `extended' for jets that extend outside the 90 percent Petrosian r-band radius. The paper is organized as follows.
In Sect.~\ref{sec:data} we present the optical and radio data.
Section~\ref{sec:sample} details our selection of a flux- and volume-limited sample.
Section~\ref{sec:evol-stages} shows our classification into active, remnant and restarted radio sources.  
In Sect.~\ref{sec:models} we present suites of semi-analytical theoretical models for active and remnant sources.
In Sect.~\ref{sec:frac-ext} we estimate the fraction of compact sources that become extended, and in Sect.~\ref{sec:diff-com-ext} we compare galaxy host properties between compact and extended sources.
Section~\ref{sec:survival} looks at the proportion of active and remnant sources as a function of jet age.
Finally, in Sect.~\ref{sec:summary} we summarize our findings.
Throughout this work, we adopt a cosmology with
$H_0 = 70 \ {\rm km} \ {\rm s}^{-1} \ {\rm Mpc}^{-1}$, $\Omega_M = 0.30$, and $\Omega_{\Lambda} = 0.70$.

\section{Data}
\label{sec:data}

Similarly to \citet{Wojtowicz.etal.2026a} and  \citet{Stasinska.etal.2025a}, our parent sample is drawn from the ROGUE I and II catalogues 
(\citealp{KozielWierzbowska.Goyal.Zywucka.2020a}; in prep.).
ROGUE I and II were built by matching objects from the SDSS DR7 \citep{Abazajian.etal.2009a} galaxy sample to radio sources from FIRST and NVSS.
ROGUE I contains objects with core radio detections close to the galaxy’s optical position, including sources with one or more radio components.
ROGUE II contains data for optical host galaxies with extended coreless radio emission.
In the following we give details on the datasets and physical parameters relevant to this work.

\subsection{ROGUE I \& II radio data}

The ROGUE I and II catalogues provide total radio fluxes at 1.4~GHz from either FIRST or NVSS. FIRST and NVSS have been matched to SDSS galaxies (see \citealp{KozielWierzbowska.Goyal.Zywucka.2020a} for details). 
ROGUE I contains 32\,616 radio sources with core emission, identified by matching FIRST detections within a 3-arcsec radius from the optical centres of galaxies, while ROGUE II identifies 7\,693 extended coreless radio emission around the host galaxy.
All radio maps have been checked by eye to make sure they correspond to the optical host galaxy and to identify extended radio emission, providing both optical and radio morphology classifications for 40\,309 objects. 

Assuming that the radio spectral energy distribution is shaped as $F_{\nu} \propto \nu^{-\alpha}$, we calculate core (for ROGUE I) and total (for ROGUE I and II) 1.4~GHz radio luminosities ($L_{1.4}^\mathrm{core}$ and $L_{1.4}^\mathrm{total}$, respectively) with a spectral index $\alpha = 0.75$ (see \citealp{KozielWierzbowska.etal.2021a}, equation 1). Radio sizes have not been provided in the original ROGUE I and II catalogues, so their measurements are provided below.

\subsubsection{Radio sizes}
\label{sec:sizes}

We measured the sizes of the radio structures using Gaussian fits from FIRST and NVSS. 
Total linear radio sizes are expressed as $D_\mathrm{radio}$ and the half sizes as $R_\mathrm{radio} \equiv 0.5 D_\mathrm{radio}$.
Sizes are estimated differently for structures with one or multiple components.

In the case of radio structures comprised of two or more Gaussian components we estimated the size of the source as the sum of the distances between the position of the most distant FIRST or NVSS component in each lobe and the position of the host galaxy. This method is similar to the one used in \citet{Goyal.etal.2026a}. 
In order to select the observation with the largest sensitivity, in a first pass the largest distance was chosen as the standard one, be it from NVSS or FIRST. Each radio map was subsequently inspected by eye, to check if the position of the measurement corresponded to the lobes, and the measurement was corrected if necessary.

For a source fitted in FIRST with a single Gaussian component, its size is taken to be equal to the major axis of its Gaussian fit deconvolved for the beam.
For point-like single-component objects (\ie those classified as `C' in the ROGUE catalogue), which make up 2\% of the final sample studied in this paper, such sizes are taken to be equal to the FIRST resolution, and are thus upper limits.
For single-component sources having an elliptical profile, (\ie classified in ROGUE as `E') those sizes are reasonably accurate.
In order to quantify their accuracy, we have compared their sizes from FIRST to those from the Very Large Array Sky Survey \citep[VLASS;][]{Lacy.etal.2020a} radio maps with 2.5-arcsec resolution, \ie twice better than FIRST. 
The average and standard deviation of the difference between FIRST and VLASS physical sizes are $\langle D_\mathrm{FIRST} - D_\mathrm{VLASS} \rangle = (1.3 \pm 3.0)$~kpc or $\langle \log D_\mathrm{FIRST} - \log D_\mathrm{VLASS} \rangle = (0.18 \pm 0.25)$~dex, considering the 70\% of `E' sources with VLASS detections. 
Single-component object sizes are thus expected to be  very slightly overestimated, but such differences have a marginal impact on our subsequent analysis relying on radio sizes. 

We note that the radio structure sizes given here have not been corrected for projection. To investigate if some of our objects are small because we see them along the jet axis, we matched our sample to \citet{Plotkin.etal.2010Aa}. Those authors identified in the SDSS DR7 catalogue BL Lacertae candidates, which are suspected to be relativistic jets viewed nearly end-on.
We have found only 52 matches among all ROGUE objects, and none in the sample considered in this paper (the `DLM-AGN' sample; see Sect.~\ref{sec:sample}).
As shown by \citet{Fanti.etal.1990a} most of the compact symmetric sources are intrinsically small and are not Doppler boosted by projection. Since our sample comprises only galaxies and not quasars, we can expect that the same applies here.

\subsection{Extra radio data}

We have matched the ROGUE I and II catalogues to VLASS \citep{Lacy.etal.2020a, Gordon.etal.2021a, Kimball.etal.2026a} and the LoTSS DR3 \citep{Shimwell.etal.2026a} within a radius of 1 and 3 arcsec respectively from the ROGUE I and II host galaxy position. 
About 75\% of our final sample is found in VLASS and 90\% in LoTSS DR3, yielding monochromatic radio core flux measurements at 3.0 GHz (VLASS) and at 150 MHz (LoTSS).
In the visual inspection of LoTSS radio maps, we have excluded from our sample 8 objects from ROGUE II that should be associated with a different host galaxy, and 3 whose radio emission coincides with the galaxy's disk indicating it is dominated by star formation.

Empirical values of the core spectral indices between two frequencies are obtained by calculating $\alpha^\mathrm{core}_{\nu_2/\nu_1} = -\log(F_2/F_1) / \log(\nu_2/\nu_1)$, with $\nu_2 > \nu_1$. To shorten our notation, we call the empirical spectral index for the core radio emission between the 3.0 and 1.4 GHz emission  $\alpha^\mathrm{core}_{3.0/1.4}$, and the one between the 1.4 GHz and 150 MHz emission $\alpha^\mathrm{core}_{1.4/0.15}$.
The angular resolutions of LoTSS, FIRST and VLASS are comparable (a few arcseconds) thus the core spectral indices calculated using these surveys are expected to be reliable. 

\subsection{Optical data}

The ROGUE catalogues have been obtained by matching radio data to both the SDSS DR7 main galaxy sample \citep[MGS;][]{Strauss.etal.2002a} and the Red Galaxy Sample \citep{Eisenstein.etal.2001a}.
In this paper we select galaxies in the SDSS MGS, which is complete down to $r$-band Petrosian magnitudes of 17.77. 

To make sure the optical spectra have sufficient quality for the spectral synthesis, ROGUE keeps only objects with $S/N \ge 10$ at the 4020~\AA\ continuum. The ROGUE catalogues also exclude a small fraction of observations where the Petrosian $r$-band half light radius is not measured or for which the stellar mass is $\leq 10^7$ \msun, which removes 0.2\% of the objects.

From the SDSS photometry database we obtain the 90 and the 50 percent Petrosian $r$-band radii ($R_\mathrm{90, opt}$ and $R_\mathrm{50, opt}$, respectively) and the concentration index ($\mathrm{CI} \equiv R_\mathrm{90, opt}/R_\mathrm{50, opt}$). The redshift ($z$) in the SDSS MGS catalogue is measured from the 3-arcsec fibre spectra. 

All optical spectra have been analysed with the \starlight \citet{CidFernandes.etal.2005a} inverse population synthesis code, modeling the spectra as a non-negative sum of simple stellar populations, convoluted with a kinematic kernel and attenuated with a single-screen dust law (using a \citealp{Cardelli.Clayton.Mathis.1989a} curve with $R_V = 3.1$). From the \starlight database \citep{CidFernandes.etal.2009a, CidFernandes.etal.2010a} we extract the average light-weighted stellar age ($\langle \log t_\star \rangle$), the 4000-\AA\ break measured in the modelled spectra ($D_{n}(4000)$), the stellar dust attenuation ($A_V^\star$), the present-day stellar mass ($M_\star$) and the stellar velocity dispersion ($\sigma_\star$). 
Emission line fluxes and equivalent widths were measured  by fitting Gaussian profiles in the residual spectra after subtracting the stellar model from the observed spectra (see \citealp{Stasinska.etal.2006a, Asari.etal.2007a} for more details).
In this work, $M_\star$ stands for the total stellar mass, obtained by scaling the stellar mass inside the fibre by the ratio between the total and fibre $z$-band photometry.
Black hole masses (\MBH) are inferred from $\sigma_\star$ using the \citet{Tremaine.etal.2002a} relation. 

\section{Sample selection}
\label{sec:sample}

\subsection{Flux- and volume-limited sample}
\label{sec:vol-flux-sample}

We draw our sample from  objects in the ROGUE I \& II catalogues that belong to the SDSS DR7 MGS database. We restrict our sample to redshifts between 0.002 and 0.4, where the lower limit removes local objects deviating from the Hubble flow \citep[e.g.][]{Ekholm.etal.2001a} and the upper limit allows the measurement of \Ha in the SDSS spectral range. 
Radio emission may be dominated by active galactic nuclei (AGN) or by star formation processes. We distinguish the two populations using the $D_{n}(4000)$ versus $L_{1.4}^\mathrm{total}/M_\star$ (DLM) diagram, keeping only galaxies classified as AGN according to equation (5) by \citet{KozielWierzbowska.etal.2021a}. This corresponds to 24\,786 objects in the ROGUE catalogues.

We further exclude a few objects based on their ROGUE I \& II radio morphology: sources marked as B (`blended') or ND (`not detected') are removed.
Due to the large NVSS beam size we also remove one-component sources (\ie sources classified as C for `compact' or E for `elongated' by \citealp{KozielWierzbowska.Goyal.Zywucka.2020a}) detected only in NVSS.  
Our final `DLM-AGN' sample contains 14\,214 objects.

\begin{figure*}[tb]
  \centering
  \includegraphics[width=0.95\textwidth, trim=0 10 610 0, clip]{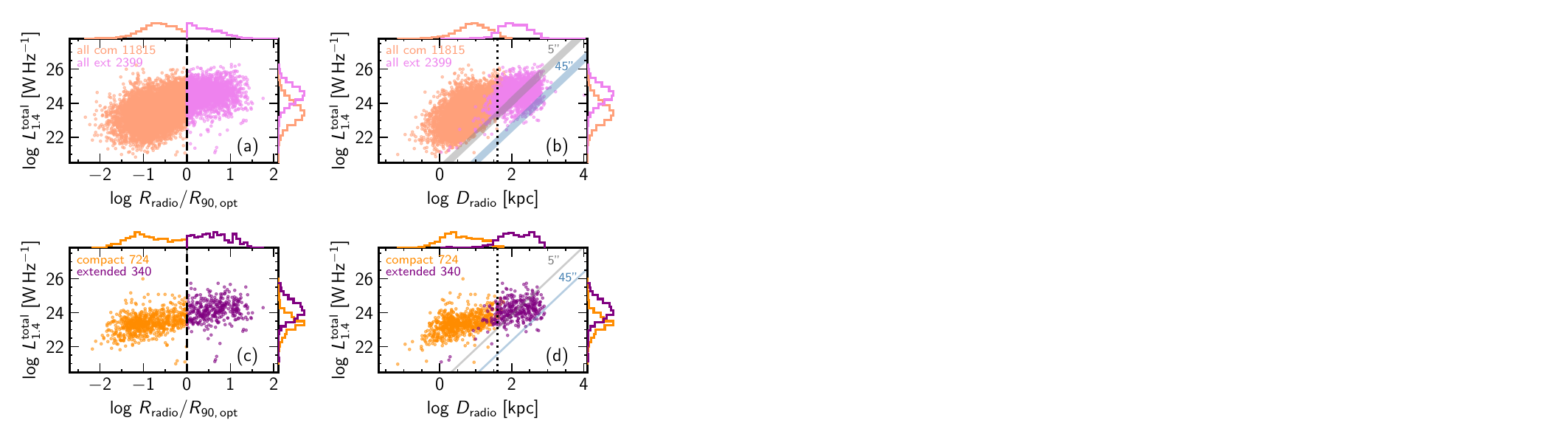}
  \caption{(a) Radio luminosity as a function of the radio half-size normalized by the galaxy's optical size (given by the 90 percent Petrosian $r$-band radius). Different colours identify compact (yellow) and extended (pink points) radio emissions. The dashed line marks our separating line at $R_\mathrm{radio}/R_{90, \mathrm{opt}} = 1$ to classify compact (smaller than the optical size) and extended (larger) jets. 
  (b) Radio luminosity versus total radio size for the same objects (i.e.\ the $P$--$D$ diagram). The vertical dotted line is the same as in fig.~1 of \citet{Baldi.2023a}, which separates resolved and unresolved sources assuming an angular resolution of 1~arcsec.
  Note that our classification based on the comparison between radio and optical sizes is almost equivalent to the one based on radio angular resolution alone.
  The shaded diagonal regions show the surface brightness sensitivity limits for $0 \leq z \leq 0.4$ considering a limiting radio flux of 1 mJy for FIRST (in grey; 5-arcsec resolution) and 2.5 mJy for NVSS (in blue; 45-arcsec resolution). The region to the bottom right of those lines is inaccessible for single-component sources.
  (c) As panel a, but restricting to objects in our flux- and volume-limited sample (see Sect.~\ref{sec:vol-flux-sample}). Compact objects are marked in orange and extended ones in purple.
  (d) As panel b, but again restricting to objects in our flux- and volume-limited sample. The diagonal regions are as in panel b, but for $0 \leq z \leq 0.1$.
  In all panels, the total number of objects in each subsample is given at the top, and marginal histograms for each subsample are shown at the top and right-hand side of each panel.
  }
  \label{fig:PDPR}
\end{figure*}

Figure~\ref{fig:PDPR} presents the overall radio characteristics of our DLM-AGN sample, which is composed of 11\,815 compact and 2\,399 extended radio sources.
The first row of panels in Fig.~\ref{fig:PDPR} shows the radio luminosity of objects in our DLM-AGN sample as a function of (a) the radio half size normalized by the galaxy's optical size (given by the 90 percent Petrosian $r$-band radius), $R_\mathrm{radio}/R_\mathrm{90, opt}$, and (b) the total radio size, $D_\mathrm{radio}$ (\ie the $P$--$D$ diagram). 
The dashed line in panel (a) marks the frontier between objects with compact ($R_\mathrm{radio}/R_\mathrm{90, opt} < 1$) and extended ($R_\mathrm{radio}/R_\mathrm{90, opt} \geq 1$) radio emissions, \ie radio sizes smaller or greater than the host galaxy optical size.
This is physically motivated by the fact that jet growth models consider the interaction of the jet with the host galaxy's interstellar medium, which can be denser than the intergalactic medium.
Most compact/extended separations are based only on the angular resolution of a given instrument. Despite this alternate approach, our definition of compact and extended objects is very similar to separations based on the $P$--$D$ plane considering resolved and unresolved sources in arcsec angular resolution observations, with the dotted line in panel (b) replicating the division in fig.~1 of \citet{Baldi.2023a}.

Fig.~\ref{fig:PDPR}(b) also shows, as diagonal shaded areas, the surface brightness sensitivity limits for single-beam observations by FIRST (grey) and NVSS (blue) for redshifts in the $0 \leq z \leq 0.4$ range. The area on the bottom right of the $P$--$D$ plane is inaccessible to those surveys. The surface brightness limit is taken to be uniform like in \citet{Hardcastle.etal.2016b}, given by the radio flux limit (1 mJy/beam for FIRST and 2.5 mJy/beam for NVSS) and the instrument resolution (5 arcsec for FIRST and 45 arcsec for NVSS). Most of the sources we classify as compact are single-sources in FIRST, so they closely follow the edge demarcated by the surface brightness limit. The region of large, low-luminosity radio sources inaccessible to FIRST, however, is partially filled by the inclusion of sources observed by NVSS, which has a lower resolution and higher sensitivity, rescuing extended sources that would otherwise be missing.

The last row of panels in Fig.~\ref{fig:PDPR} shows the same as the first row, but for our flux- and volume-limited sample containing 1\,064 radio sources, out of which 724 are classified as compact and 340 as extended. 
The redshift cut of $z \leq 0.1$ retains objects with $r$-band absolute magnitudes $< -20.45$ and, more crucially, selects an optically 95\%-complete sample down to $\log M_\star/\mathrm{M_\odot} = 10.7$ (estimated in the same way as by \citealp{Pozzetti.etal.2010a}). This allows us to separate our sample into stellar mass bins to isolate the effect of the host galaxy size.
We further apply a radio flux limit of $F_{1.4} \geq 10$~mJy due to the difference in flux ranges in the compact and extended samples as shown below. 
The diagonal lines for the surface brightness limit in panel (d) consider a redshift range of $z = 0$--$0.1$.


\begin{figure}[tb]
  \centering
  \includegraphics[width=0.9\columnwidth, trim=10 0 10 10
  25, clip]{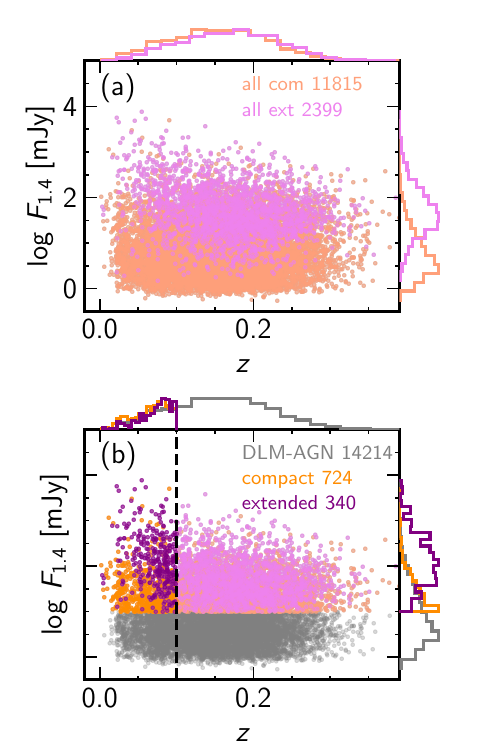}
  \caption{Observed total radio flux at 1.4~GHz as a function of redshift. 
  (a) All compact (light orange) and extended (pink points) radio sources in the parent DLM-AGN sample. Objects with extended radio emission have higher 1.4~GHz fluxes on average for all redshifts.
  (b) Compact (light orange) and extended radio objects (pink) in the parent sample restricting to $F_{1.4} \ge 10 \,\mathrm{mJy}$. The vertical dashed line demarcates our volume-limited sample ($z \le 0.1$).
  Compact (orange) and extended (purple) sources in our flux- and volume-limited ($z \le 0.1$) sample are overplotted.
  Our parent sample is shown on the background as grey points.
  In all panels, the total number of objects in each subsample is given at the top, and marginal histograms for each subsample are shown at the top and on the right-hand side.
  }
  \label{fig:Lz}
\end{figure}

Figure~\ref{fig:Lz} shows the DLM-AGN sample as grey dots, superimposed by (a) our full compact (light orange) and extended (pink) samples and (b) our flux- and volume-limited compact (orange) and extended (purple) samples. The vertical dashed line in panel b shows our redshift cut. The extended sample is composed mostly of radio sources with observations much larger than the FIRST beam size, whereas the compact sample goes down to smaller fluxes due to the surface brightness detection limit. 

In summary, measurements of radio sizes for the full DLM-AGN sample have allowed us to classify objects into compact and extended radio sources. 
We have found that compact radio sources reach lower radio fluxes than extended ones (see Fig.~\ref{fig:Lz}), which motivated our radio flux cut. 
A redshift cut at $z = 0.1$ lets us compare host galaxies of compact and extended radio sources down to lower stellar mass.
Thus in the remainder of the paper our analysis is restricted to the 1\,064 radio sources with $F_{1.4} \geq 10$~mJy and $z \leq 0.1$. 

\subsection{Removing optically active radio galaxies}

\begin{figure}[tb]
  \centering
  \includegraphics[width=.8\columnwidth, trim=20 15 20 20, clip]{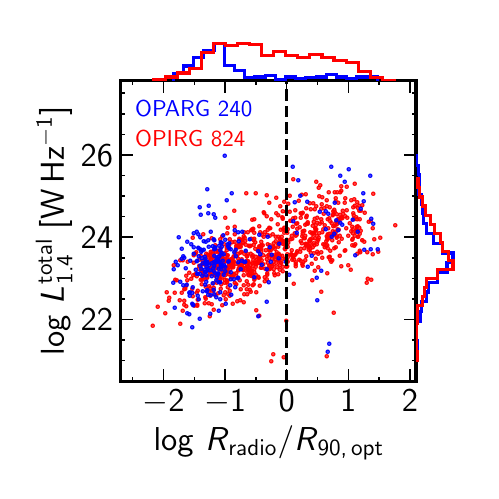}
  \caption{
  As Fig.~\ref{fig:PDPR}(c), but separating our sample into OPARG and OPIRG (\ie radio galaxies with and without optical AGN activity, respectively). Marginal histograms show the distributions of radio luminosity (right) and the quotient of radio to optical size (top) for the two subsamples.
  Most OPARGs have small jet ages and are thus compact radio sources. 
  }
  \label{fig:OPARG-OPIRG}
\end{figure}

Several studies comparing compact and extended radio sources have found that compact sources are preferentially hosted by galaxies with younger stellar populations and later-type morphologies \citep[\eg][]{Miraghaei.Best.2017a, Meusinger2024}. Systematic differences in accretion mode have been found between low-excitation radio galaxies (LERGs) more commonly associated with extended jets and high-excitation radio galaxies (HERGs) generally associated with compact sources \citep[\eg][]{Hardcastle.Evans.Croston.2007a, Best.Heckman.2012a, Turner.Shabala.2015a}. \citet{Stasinska.etal.2025a} proposed replacing the LERG/HERG classification with a division into optically active (OPARGs) and optically inactive radio galaxies (OPIRGs) which is physically based in that it directly relates to the excitation mechanism of the emission lines.

OPARGs are defined as galaxies with \Ha equivalent widths $\wha \geq 3$~\AA, while OPIRGs have $\wha < 3$~\AA\ or no \Ha\ detection. The empirical threshold of 3~\AA\ marks the regime where the observed ionization can be explained entirely by hot low-mass evolved stars, without requiring an AGN \citep[\eg][]{Stasinska.etal.2008a, CidFernandes.etal.2011a}. In addition to being hosted by galaxies with younger stellar populations than OPIRGs \citep{Stasinska.etal.2025a}, OPARGs are powered by a different accretion mode \citep{Stasinska.etal.2025a, Wojtowicz.etal.2026a} similarly as has been suggested for HERGs as opposed to LERGs
\citep[\eg][]{Hardcastle.Evans.Croston.2007a, Best.Heckman.2012a, Ineson.etal.2015a}.

Figure~\ref{fig:OPARG-OPIRG} shows $\log L^\mathrm{tot}_{1.4}$ versus $\log R_\mathrm{radio}/R_\mathrm{90,opt}$ for our flux- and volume-limited sample after separating the sources into OPARGs and OPIRGs. Most OPARGs are compact radio sources, whereas OPIRGs span the full range of $R_\mathrm{radio}/R_\mathrm{90,opt}$. This concentration of OPARGs among compact sources is likely to contribute to the host-galaxy differences previously reported between compact and extended radio sources. Since our goal is to compare compact and extended jets at fixed accretion mode, we exclude OPARGs from the remainder of the analysis and retain only OPIRGs in our flux- and volume-limited sample.

\section{Differentiating radio evolutionary stages }
\label{sec:evol-stages}

Not all radio jets are currently active \citep[\eg][]{Morganti.2024a}. Some may be remnant sources that have recently switched off their jet activity, and some may be jets with intermittent activity that are in a `restarted' phase. 
We thus classify our sources into three radio evolutionary stages (active, remnant and restarted) using a combination of morphological and multifrequency radio data. The ROGUE I and II catalogues provide radio morphological by-eye classifications based on FIRST and NVSS radio maps. For the 824 OPIRGs in our flux- and volume-limited sample, all have 150 MHz core flux data from LoTSS DR3 and 607 objects have 3.0 GHz core flux data from VLASS.


\begin{figure}[tb]
  \centering
  \includegraphics[width=.8\columnwidth, trim=20 15 20 20, clip]{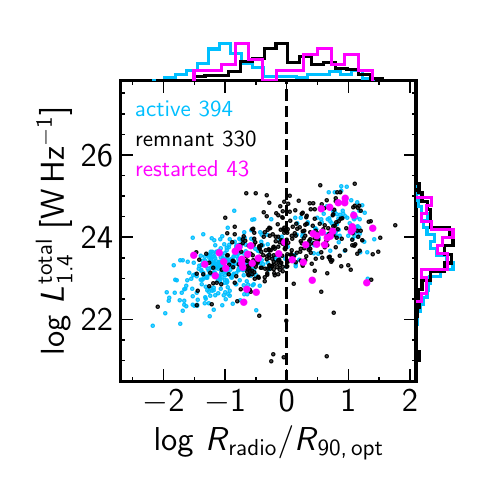}
  \caption{
  Radio luminosity versus radio-to-optical size; the vertical dashed line demarcates our limit between compact and extended sources. Objects that have been unambiguously classified as having active radio cores are shown in light blue; remnant radio cores in black, and restarted sources (radio cores or double-double jets) in magenta. Marginal histograms show the distributions of  $L_{1.4}^\mathrm{total}$ and $R_\mathrm{radio}/R_{90, \mathrm{opt}}$ for each subsample.
  }
  \label{fig:remnant-restarted}
\end{figure}

We use three criteria to tag radio sources as a likely remnant source. (1) For galaxies detected in VLASS, we tag as remnant those with steep slopes, $\alpha^\mathrm{core}_{3.0/1.4} > 1$, which we adopt as a limit indicating ceased central radio activity \citep[\eg][]{Komissarov1994, Murgia.etal.2011a}.
(2) For galaxies in ROGUE I, thus with a FIRST core emission, but no corresponding VLASS detection, we assume $\alpha^\mathrm{core}_{3.0/1.4} = 1$ and predict its 3.0~GHz emission. If the predicted 3.0~GHz flux is larger than 0.7~mJy, which is the flux detection limit in VLASS, the core is fainter than it would be if it had not switched off, so those objects are also tagged as remnants.  
(3) For galaxies in ROGUE II, thus without a FIRST core emission, we tag as remnant those which are also undetected in VLASS. Our subsample of remnant radio sources comprises 330 objects (\ie $\sim 40\%$ of our objects), out of which 105 have VLASS data.

Restarted sources are those which show signs of more than one cycle of jet activity. We use two criteria to detect them. (1) Using the radio morphological classification from ROGUE I and II, we find 4 sources with double-double morphology. 
(2) For galaxies with radio core emission and for which radio data exist at all three frequencies (150 MHz, 1.4 and 3.0 GHz), we can define a spectral curvature index similar to the one defined by \citet{Murgia.etal.2011a, Raj.etal.2025a}: $\mathrm{SPC} \equiv \alpha^\mathrm{core}_{3.0/1.4} - \alpha^\mathrm{core}_{1.4/0.15}$. 
In our sample, we tag 43 sources with $\mathrm{SPC} \leq -0.5$ as restarted. The reasoning behind the SPC criterion is that, after the radio activity switches off, the radio emission at low frequencies drops more slowly than at high frequencies (see \eg \citealp{Hardcastle.2018b}). Thus the emission from a previous activity is brighter at low frequencies, which makes the slope of the radio spectra greater at lower frequencies, resulting in a smaller SPC than that of continuous radio jet activity. In other words, smaller SPC values indicate a concave radio spectrum.

Active sources are those which are not classified as restarted or remnant. We also remove 57 candidate active sources which have no VLASS data to avoid keeping ambiguous sources in our sample; this is only a small fraction of our sample and should not affect our main results. 
Figure~\ref{fig:remnant-restarted} shows our subsample of 394 active, 330 remnant and 43 restarted radio sources in the $\log L^\mathrm{tot}_{1.4}$ versus $R_\mathrm{radio}/R_\mathrm{90, opt}$ plane. In the remainder of the paper, we exclude restarted sources and keep only sources in the active and remnant phases. Our final sample of 724 sources comprises 484 compact and 240 extended radio sources.

\section{Measuring jet ages from theoretical models}
\label{sec:models}

Jet ages allow us to draw conclusions about the distribution of compact and extended sources.
In this section, we use theoretical models to estimate the ages of radio sources from observable parameters.

Unlike studies that infer source ages through dynamical modelling of the radio surface brightness distribution \citep[\eg][]{Shabala.etal.2020a, Quici.etal.2025a}, our goal is to develop simple age estimators that can be applied uniformly to large samples using only globally measured radio properties.
We therefore construct a set of theoretical models tailored to span the observed range of radio luminosities and linear sizes of our sources.

We use the semi-analytical radio galaxy evolution models of \citet{Hardcastle.2018b}.
These models were developed to describe the evolution of powerful radio galaxies expanding into realistic group and cluster environments. They incorporate dynamics and energetics results from numerical simulations without assuming self-similar expansion of the lobes and shocks.
Although originally developed for powerful FR~II-like radio galaxies, we use them here as a phenomenological model of radio-source evolution. Some objects in our sample may not satisfy the underlying physical assumptions of the models, so these results should be interpreted as a qualitative evolutionary guide.

The main free parameters are the fraction of energy supplied by the jet that is stored as internal energy of the relativistic lobe plasma ($\xi$), the electron energy index ($q$), the electron-to-magnetic energy density ratio parameter ($\zeta$), the external atmosphere model, and the redshift $z$, which determines losses due to inverse-Compton scattering of the cosmic microwave background. For the atmosphere model, we use the universal pressure profile of \citet{Arnaud.etal.2010a}, parameterized by $M_{500}$, the total gravitating mass enclosed within the radius $R_{500}$ inside which the mean density is 500 times the critical density of the Universe.

Following \citet{Hardcastle.2018b}, we adopt the standard parameters in that work: $\xi = 0.4$, motivated by numerical simulations; $q = 2.1$, corresponding to an injection spectral index $\approx 0.55$ expected for particle acceleration at strong shocks; $\zeta = 0.1$, meaning that the magnetic-field energy density is 10\% of the radiating electron energy density; a universal pressure profile with $M_{500}=10^{14} \mathrm{\,M_\odot}$, representative of poor cluster environments typical for radio galaxies; and $z = 0$, given the redshift limit of $0.1$ for our sample. All remaining parameters were kept at their default values as in the paper and in the publicly available implementation of the code. Radiative and adiabatic losses were included throughout the source evolution.
The models predict the radio luminosity at different observing frequencies, from which we derive theoretical spectral indices $\alpha^\mathrm{H18}_{\nu_2/\nu_1}$, together with the evolution of the jet linear size. We construct models for both the active and remnant phases.

\subsection{Theoretical models for the active phase}

\begin{figure}[tb]
  \centering
  \includegraphics[width=.8\columnwidth, trim=0 0 0 0]{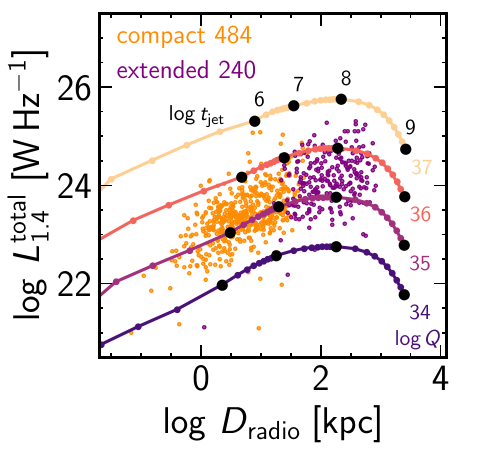}
  \caption{
  $P$--$D$ diagram for compact (orange) and extended (purple) objects in our flux- and volume-limited sample of active and remnant OPIRGs. Lines show radio jet evolution models from \citet{Hardcastle.2018b} for radio jet powers $\log Q \mathrm{\,[W]} = 34, 35, 36$ and $37$ (dark blue, purple, red and yellow lines). Models with $\log Q \mathrm{\,[W]} = 32, 33, 38$ and $39$ have also been run but are not shown for clarity.
  Jet ages can be read from the log-scale marks along each jet model curve: black dots indicate jet ages $10^6, 10^7, 10^8$ and $10^9$~yr, with small coloured dots representing 1/10 of each decade.
  }
  \label{fig:PDh18}
\end{figure}

For the active phase, we have  computed models for jet powers in the range $Q = 10^{32}$--$10^{39}\mathrm{\,W}$ in steps of 1 dex, considering a constant jet power up to 1 Gyr.
Figure~\ref{fig:PDh18} shows the evolutionary tracks for models with $Q = 10^{34}$--$10^{37}\mathrm{\,W}$ overlaid on the $P$--$D$ diagram for our compact and extended sources. Each curve represents the temporal evolution of a source with fixed jet power, while black dots indicate source ages of 1, 10, 100, and 1000 Myr.
For each active radio source in our sample, we interpolate our models on the $\log L_{1.4}$--$\log D_\mathrm{radio}$ plane, obtaining an estimate of the jet power $Q_\mathrm{H18}$ and jet age $t_\mathrm{H18}$. 
It is worth noting that, considering the evolutionary tracks for the active phase and the surface brightness limit shown in Fig.~\ref{fig:PDPR}d, our sample follows sources in the $Q = 10^{34.7}$--$10^{36}\mathrm{\,W}$ range.

\begin{figure}[tb]
  \centering
  \includegraphics[width=0.82\columnwidth, trim=0 45 0 10]{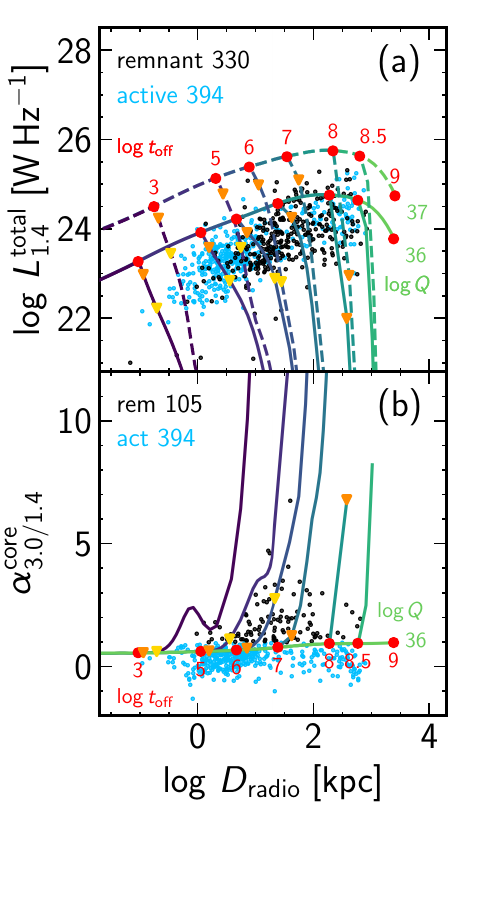}
  \caption{
  (a) $P$--$D$ diagram and (b) 3.0 to 1.4 GHz core spectral index versus radio size for active (light blue) and remnant (black points) radio sources.
  Overplotted curves are \citet{Hardcastle.2018b} models for remnant sources with switch-off times $\log t_\mathrm{off} \mathrm{\,[yr]}= 3.0, 5.0, 6.0, 7.0, 8.0, 8.5$ and $9.0$. 
  Switch-off times are marked with red dots and labelled in red. Orange triangles mark the models at $2 \, t_\mathrm{off}$ and yellow  triangles at $10 \, t_\mathrm{off}$.
  For clarity, panel (a) only shows models for jet powers of $10^{36}$ (solid) and $10^{37}$~W (dashed lines), and panel (b) only for $10^{36}$~W. The complete suite of models covers a larger range of jet powers and switch-off times. Remnant sources in panel (b) comprise only those with VLASS data.
  }
  \label{fig:PDalpha}
\end{figure}

\subsection{Theoretical models for the remnant phase}

\begin{figure*}[!bt]
  \centering
  \includegraphics[width=\textwidth, trim=0 600 0 0]{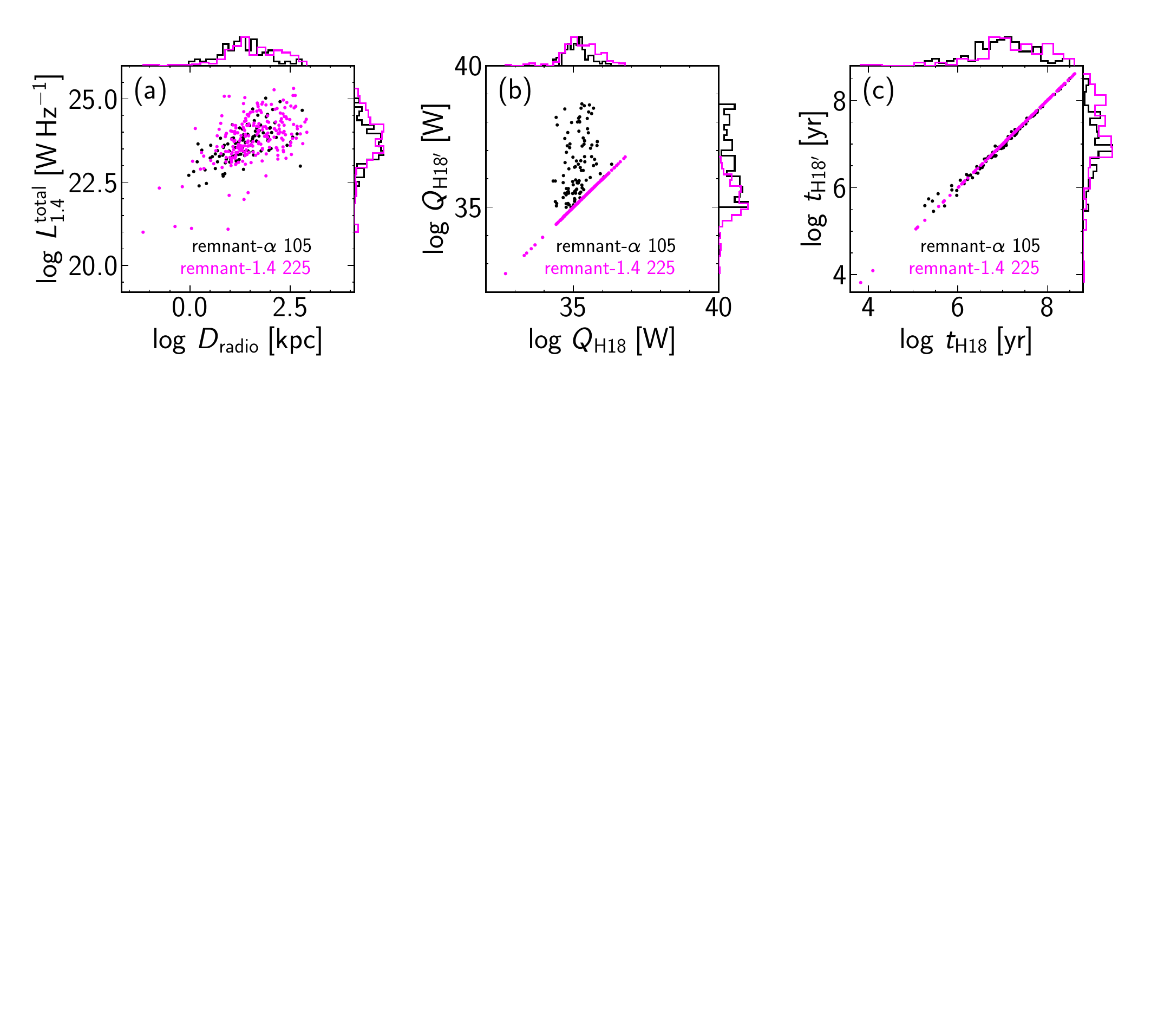}
  \caption{
  All panels show remnant sources only. Remnant sources have been divided into those with both 1.4 and 3.0~GHz radio core data (black points), for which we can calculate $\alpha_{3.0/1.4}^\mathrm{core}$ and infer their jet parameters from the remnant models, and those with only 1.4 GHz data (magenta points). Marginal histograms show the distributions of $x$ and $y$-axis parameters for both remnant subsamples. 
  (a) $P$--$D$ diagram. (b) Comparison between jet powers from the full suite of models ($Q_\mathrm{H18}^\prime$) and for the active phase only ($Q_\mathrm{H18}$). Jet powers obtained from models for remnant jets differ by up to three orders of magnitude from those obtained from models for active jets. (c) As panel b but for jet ages. 
  Jet ages for remnant and active jet models are however in good agreement.
  }
  \label{fig:PDrem}
\end{figure*}

For the remnant phase, we have also computed models for jet powers in the range $Q = 10^{32}$--$10^{39}\mathrm{\,W}$ in steps of 1 dex, but considering a constant jet power up to a certain switch off time $t_\mathrm{off}$. The values considered were $\log t_\mathrm{off} \mathrm{\,[yr]} = 1, 2, 3, 4, 5, 6, 7, 8, 8.5$ and $9$, following the evolution of the remnant jet up to an age of 1 Gyr. 

Figure~\ref{fig:PDalpha} shows a subset of our models for the remnant phase on the two observable planes we use to interpolate the models. Panel (a) shows the $P$--$D$ diagram for our active (light blue) and remnant (black points) sources. For clarity, we only show models for $Q = 10^{36}$ and $10^{37}$~W and $\log t_\mathrm{off} \mathrm{\,[yr]} = 3, 5, 6, 7, 8, 8.5$ and $9$. We note that the size of the jet increases by very little after it switches off, whereas its 1.4-GHz luminosity drops quite quickly. Panel (b) shows $\alpha_{3.0/1.4}^\mathrm{core}$ versus radio size for our remnant and active sources with VLASS data, overlaid on the model for $Q = 10^{36}$~W for the same set of switch-off times. 

We estimate the model parameters for each of our radio sources in a two-step process. From their position on the $\alpha_{3.0/1.4}^\mathrm{core}$ versus $\log D_\mathrm{radio}$ plane and considering only models for $Q = 10^{36}$~W, we interpolate the models to obtain the remnant jet age ($t_\mathrm{H18r}$) and switch-off time ($t_\mathrm{H18r,off}$). 
We then use $L_{1.4}^\mathrm{total}$ to interpolate all models and obtain the jet power before it switched off, $Q_\mathrm{H18r}$. This two-step process yields similar results to a single three-parameter fit ($t_\mathrm{H18r}$, $t_\mathrm{H18r,off}$ and $Q_\mathrm{H18r}$) using all remnant models and all three observables ($D_\mathrm{radio}$, $\alpha_{3.0/1.4}^\mathrm{core}$ and $L_{1.4}^\mathrm{total}$) at once.

When discussing active and remnant radio sources together, we denote the jet ages and powers by $t_\mathrm{H18^\prime}$ and $Q_\mathrm{H18^\prime}$ to indicate that they have been derived from different sets of theoretical models. For the 105 remnant sources with VLASS 3.0-GHz data, we use the remnant-phase models to estimate $t_\mathrm{H18r}$ and $Q_\mathrm{H18r}$. For the remaining remnant sources, as well as for all active sources, the parameters are estimated from the active-phase models.

To assess whether active-phase models provide reasonable jet ages for remnant sources lacking 3.0-GHz data, we compare the parameters inferred from the active- and remnant-phase models for the 105 remnants with VLASS observations.
Figure~\ref{fig:PDrem}(a) shows that remnant sources with (black) and without (magenta) 3.0-GHz data occupy the same locus in the $P$--$D$ diagram, suggesting that the VLASS subsample is representative of the full remnant population. Panel (b) compares the jet powers inferred from the active- and remnant-phase models. They can differ by up to three orders of magnitude because the 1.4-GHz luminosity declines rapidly after the jet switches off. Constraining the pre-switch-off jet power therefore requires an estimate of the switch-off time, $t_\mathrm{H18r,off}$, which is pinned down by the core spectral index $\alpha_{3.0/1.4}^\mathrm{core}$. We therefore do not use $Q_\mathrm{H18^\prime}$ for remnant sources without multifrequency radio data.
Panel (c) compares the jet ages inferred from the active- and remnant-phase models. The two estimates follow an approximately one-to-one relation, with differences of $-0.01 \pm
0.09$ dex (mean and standard deviation). This agreement is expected because both $t_\mathrm{H18}$ and $t_\mathrm{H18r}$ are primarily determined by $D_\mathrm{radio}$, which changes very little after the jet switches off. We therefore adopt $t_\mathrm{H18^\prime}$ for both active and remnant radio sources throughout the remainder of this paper.

\section{How many compact sources become extended?}
\label{sec:frac-ext}

\begin{figure}[tb]
  \centering
  \includegraphics[width=0.9\columnwidth, trim=140 15 650 0, clip]{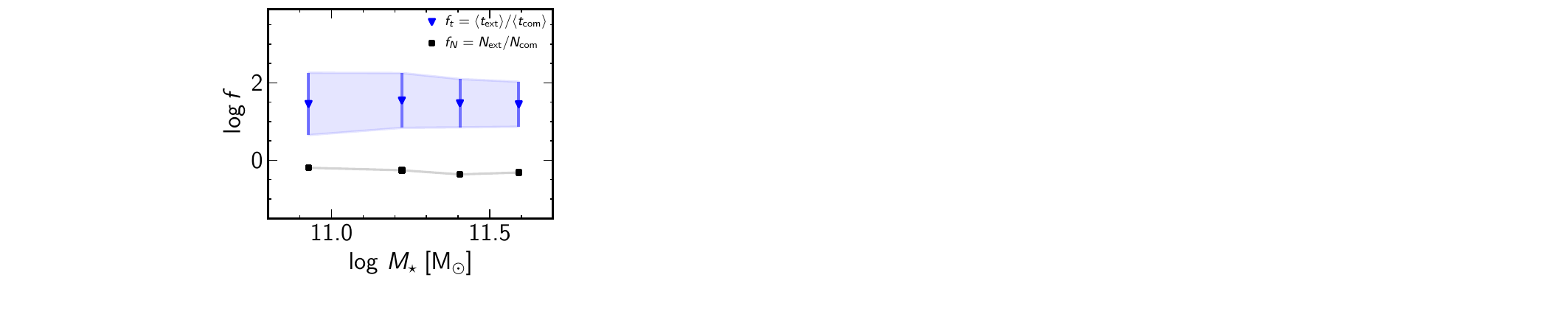}
  \caption{
  Log of fraction $f$ of extended to compact sources as a function of host galaxy stellar mass.
  The fraction $f$ is calculated from the number counts of extended to compact sources within a $\log M_\star$ bin (\ie $f_N \equiv N_\mathrm{ext}/N_\mathrm{com}$; black squares) and from the quotient between average ages of extended to compact sources (\ie $f_t \equiv \langle t_\mathrm{H18^\prime,ext} \rangle/\langle t_\mathrm{H18^\prime,com} \rangle$; blue triangles).
  Shaded regions mark the standard deviations.
  The observed fraction of extended sources is roughly two orders of magnitude smaller than predicted from their ages. 
  }
  \label{fig:frac-no-OPARG}
\end{figure}

The census of extended and compact sources is an important piece in the puzzle to understand the evolution of jets.
Several claims have been made about the overabundance of compact sources in comparison to extended sources \citep{KunertBajraszewska.Thomasson.2009a, Stanghellini.etal.2025a} leading to the idea of the existence of a large number of `compact faders'. 
In the following we quantify this in our local flux- and volume-limited sample. 
Figure~\ref{fig:frac-no-OPARG} shows fraction $f$ of extended with respect to that of compact radio sources in stellar mass bins. The underlying assumption is that the host galaxy mass is not expected to change during a jet's lifetime.

We have two estimates for $f$ in each stellar mass bin. Black squares show the fraction $f_N$ calculated directly from the quotient between the number count of extended ($N_\mathrm{ext}$) and compact sources ($N_\mathrm{com}$). Here we consider all active and remnant sources. Blue triangles show the quotient $f_t$ between average ages of extended ($\langle t_\mathrm{H18^\prime,ext} \rangle$) to compact sources ($\langle t_\mathrm{H18^\prime,com} \rangle$), with the shaded region marking the propagation of the standard deviations to $f_t$.
The quotient between number counts $f_N$ is $\leq 1$.
The quotient between radio jet ages $f_t$ is an estimate of the expected extended-to-compact number count fraction if all compacts reached the extended stage. What is striking from this estimate is that it is roughly $1.6$--$1.8$ orders of magnitude larger than $f_N$, which suggests only 1 out of every 40--70 radio compact sources can grow beyond the optical host environment. 
We see no clear trend for the extended-to-compact fractions $f_N$ and $f_t$ with host galaxy stellar mass. 

We note that the multifrequency radio data allow us to compile a large sample of remnant and active radio sources.
A caveat of our source-by-source analysis is that the radio surface brightness sensitivity limit may bias any sample against large low luminosity sources as discussed in Sect.~\ref{sec:vol-flux-sample}. 
In our sample this bias is partially mitigated by the inclusion of NVSS observations for extended sources, which reach lower resolution and higher sensitivity than FIRST observations and allow the detection of sources five times larger at a fixed radio luminosity. 
In addition, the results by \citet{Capetti.etal.2020a} suggest that compact sources in FIRST do not commonly have extended emission. They matched `FR 0' (\ie compact radio sources) at $z < 0.05$ observed in FIRST to LOFAR observations. Out of 66 FR 0s found in the LOFAR dataset, only 12 had extended emission.
Our results are also in qualitative agreement with \citet{Hardcastle.etal.2019a, Pierce.etal.2026a}, who used simulated LOFAR source populations accounting for flux and surface brightness limits. 
\citet{Hardcastle.etal.2019a} found that models with a uniform lifetime distribution underpredict the fraction of small, low-luminosity sources, which is better reproduced by a uniform log-lifetime distribution.
Using improved size measurements from high-resolution LOFAR images, \citet{Pierce.etal.2026a} favoured a population dominated by short-lived sources, typically of lower jet power.
These studies are consistent with our interpretation that many compact sources have active lifetimes too short to grow beyond their host galaxies.

\section{Do the properties of galaxies hosting compact and extended jets differ?}
\label{sec:diff-com-ext}

\begin{figure}[tb]
  \centering
  \includegraphics[width=0.9\columnwidth, trim=120 5 650 10, clip]{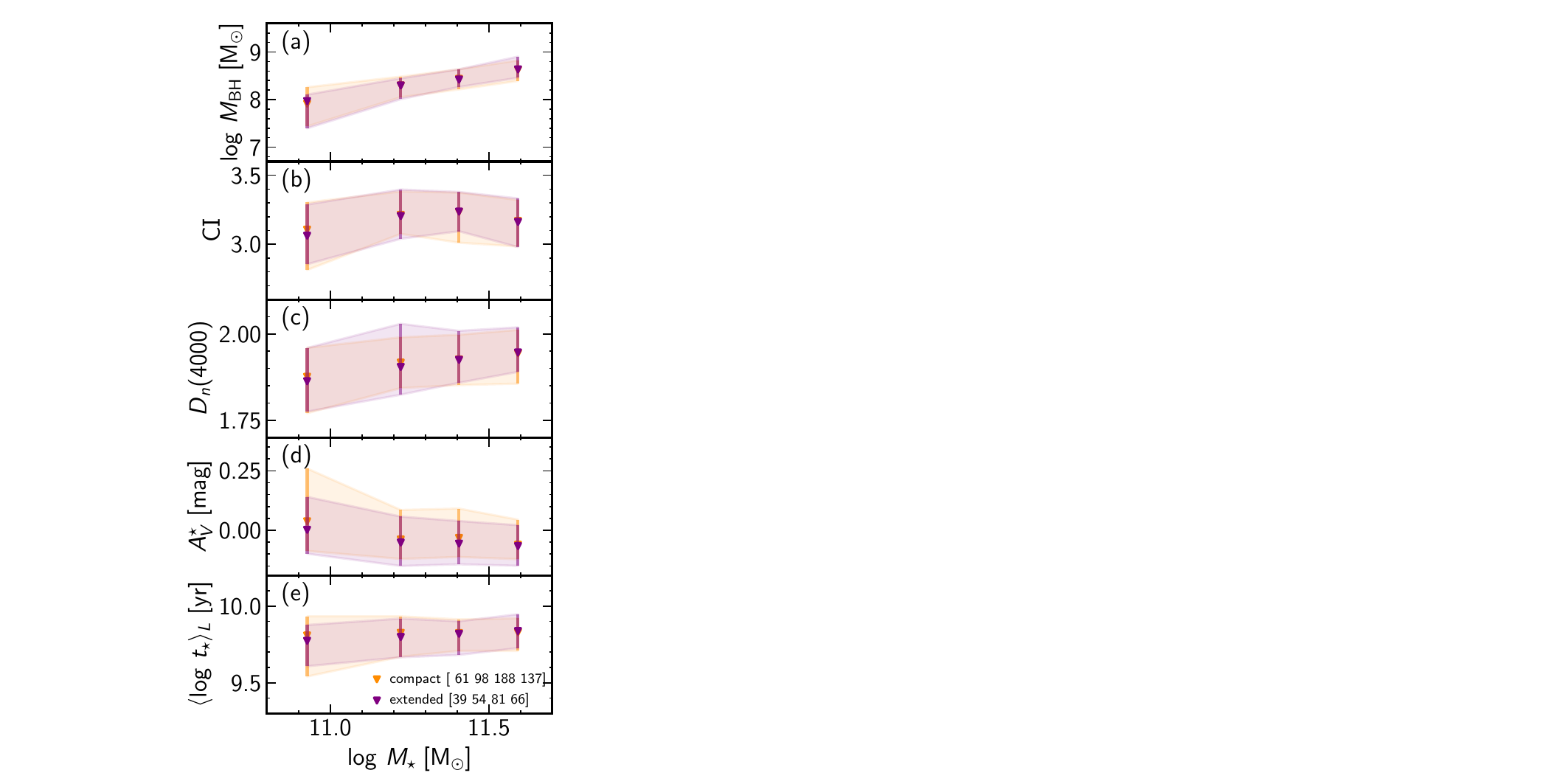}
  \caption{
  Comparison of several galaxy host properties between extended (purple) and compact (orange) radio sources as a function of host galaxy stellar mass.
  Triangles mark the median and the shaded region the 16th to 84th percentiles. The ordinate in each panel corresponds to (a) black hole mass, (b) concentration index, (c) 4000-\AA\ break, (d) stellar dust attenuation, and (e) mean light-weighted stellar age. 
  The number of compact and extended sources in each $\log M_\star$ bin is given in the bottom panel.
  Galaxy properties are mostly indistinguishable between compact and extended sources, with the exception of the dust attenuation, whose distribution extends to higher values for compact radio sources.
  }
  \label{fig:comp-no-OPARG}
\end{figure}

Figure~\ref{fig:comp-no-OPARG} compares host galaxy properties between compact (orange) and extended (purple) radio emissions as a function of stellar mass. Triangles show the median and shaded regions the 16th and 84th percentiles of galaxy parameters. Panels show (a) the black hole mass, (b) the concentration index, (c) the 4000-\AA\ break, (d) the stellar dust attenuation, and (e) the mean stellar age (see Sect.~\ref{sec:data} for how those parameters have been obtained).

All parameters are quite similar, except for $A_V$.
Larger $A_V$ values (thus greater line-of-sight dust attenuation) for compact sources suggest larger gas column densities, as dust is closely associated with interstellar gas.
This larger gas column density could affect the propagation of radio jets, but the present data is unable to establish a clear link between the ISM and jet confinement.

Black hole masses, concentration indices (larger CI values are associated with more early-type galaxies), stellar ages from optical spectra modelling ($\langle \log t_\star \rangle$), and $D_{n}(4000)$ (which is an empirical indicator of stellar population ages) do not differ for host galaxies of compact or extended radio sources.
The absence of large differences in host galaxy properties of compact and extended radio sources suggests that the evolution of radio jets is not primarily determined by the global properties of their hosts. It may instead depend on the physical conditions of the surrounding gaseous environment. Another possibility is that the launching of jets in compact faders is due to the tidal disruption of stars \citep{Readhead.etal.2024a, Sullivan.etal.2024a}.

\begin{figure*}[bt]
  \centering
  \includegraphics[width=1\textwidth, trim=120 280 85 0]{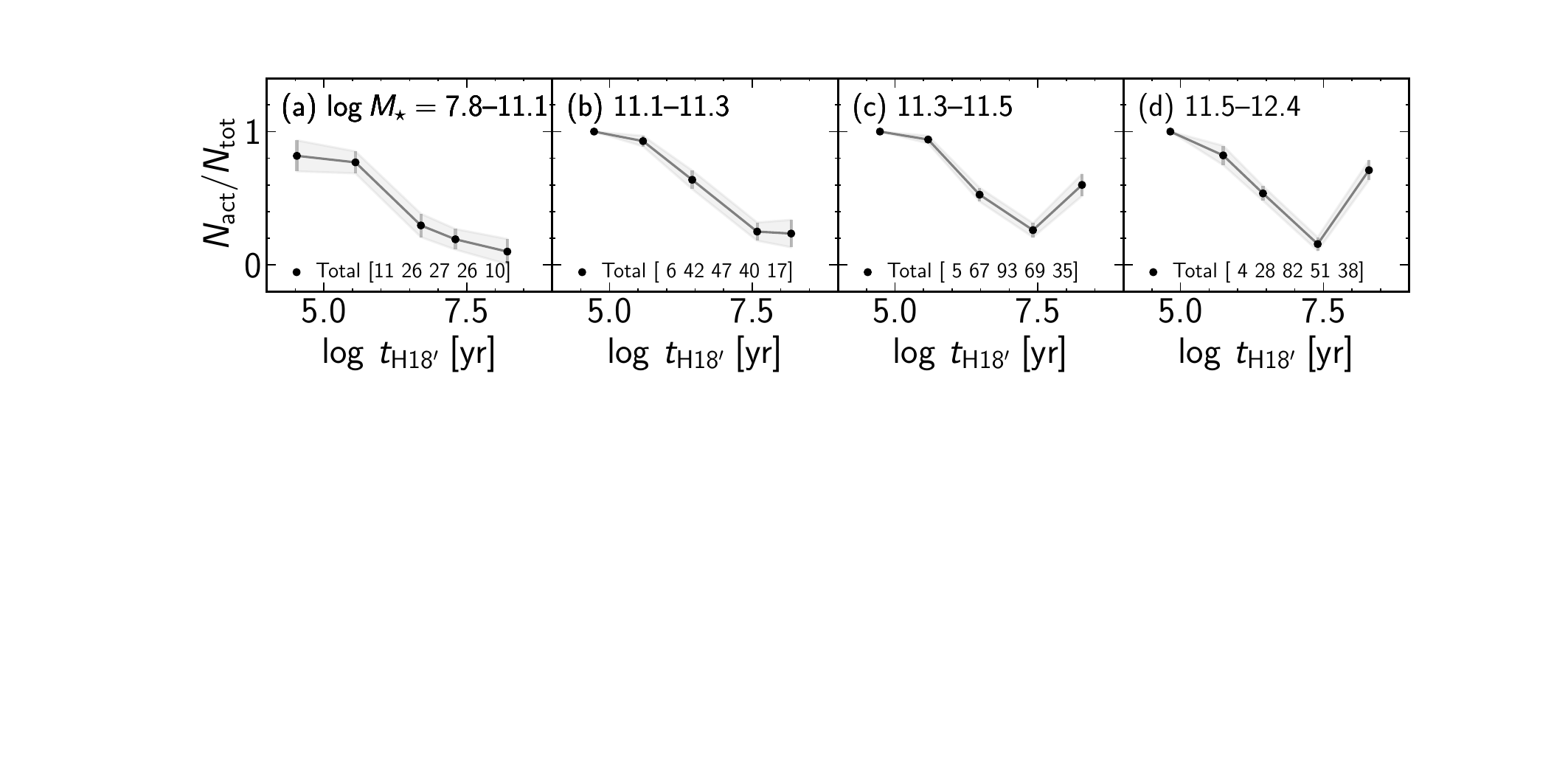}
  \caption{Fraction of the number of active to total (remnant plus active) sources as a function of jet age in $\log M_\star/\mathrm{M_\odot}$ bins (range indicated at the top of each panel). The total number of sources in each mass bin is given at the bottom; error bars and shaded regions show the binomial uncertainty on the fraction $N_\mathrm{act}/N_\mathrm{tot}$.
  }
  \label{fig:frac-active}
\end{figure*}

\section{Active and remnant radio sources across jet ages}
\label{sec:survival}

By comparing the populations of active and remnant FR~IIs with models of remnant lobe evolution, \cite{Godfrey.Morganti.Brienza.2017a} have predicted the fraction of ultrasteep remnants (defined by their 74 MHz--1.4 GHz spectral index) at low redshifts ($z < 0.5$) to be around 10\%. Using simulated radio-source populations with different jet lifetime distributions, \citet{Hardcastle.2018b} showed that the observed remnant fraction depends on the assumed lifetime distribution, obtaining remnant fractions of 20 and 34\% for two different simulated samples, with the larger fraction corresponding to shorter jet lifetimes.
Motivated by these results, we investigate what the relative numbers of active and remnant sources in our sample imply about the duration of radio jet activity. We first examine how the fraction of active sources varies with model-derived jet age. We then use the same age estimates in a survival analysis to infer the characteristic lifetime of radio jets.

We define the active fraction as the number of active radio sources divided by the total number of active and remnant sources, $N_\mathrm{act}/N_\mathrm{tot}$. Figure~\ref{fig:frac-active} shows this fraction as a function of model-derived jet age in bins of stellar mass.
The shaded region is the binomial uncertainty on the fraction $f_\mathrm{act} = N_\mathrm{act}/N_\mathrm{tot}$, which is calculated as $\sqrt{f_\mathrm{act} (1 - f_\mathrm{act})/N_\mathrm{tot}}$. 
For the two least massive bins, the proportion of active sources decreases with $t_\mathrm{H18}$, which means most of the oldest (thus largest) radio sources in our sample have a remnant radio core. The same happens in the two most massive bins, except for the jet ages larger than 100 Myr. Here the fraction of active sources increases drastically. This may however be the effect of a restarted jet activity in large radio sources where the extended structure is already dying, but the radio core (on which we base our remnant and active classification) is restarted. This interpretation is consistent with the conclusions of \citet{Jurlin.etal.2020a}, who argued that remnant and restarted phases are integral parts of the life cycle of massive radio galaxies, and with the finding by \citet{Shabala.etal.2008a} that the duration of the quiescent phase decreases with increasing galaxy mass, making it more likely to observe a restarted core while the older outer jet structure is still detectable.

\begin{figure}[bt]
  \centering
  \includegraphics[width=0.85\columnwidth, trim=20 10 20 0]{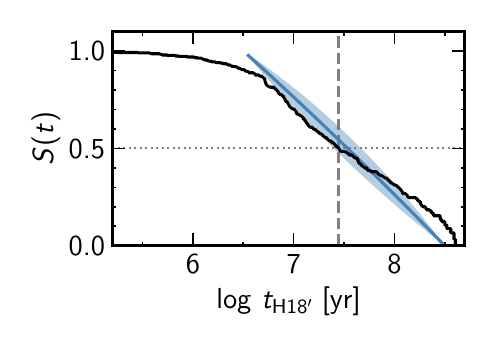}
  \caption{
  Probability of jet survival $S(t)$ as a function of jet age. The curve has been calculated using the Kaplan–Meier estimator (see text for details), treating a remnant source's model-derived age as the time at which its jet switched off, and an active source's model-derived age as a lower limit of its jet lifetime. $S(t)$ gives the probability that a jet is active after a time $t$. The dotted horizontal line marks $S(t) = 0.5$, and the intersecting dashed vertical line marks the jet age of $30$~Myr, which corresponds to a 50\% survival probability. 
  The blue line shows the survival function obtained by integrating the active-phase lifetime distribution inferred by \citet{Quici.etal.2025a} from remnant radio galaxies. The shaded region reflects the uncertainty in their power-law exponent.
  }
  \label{fig:survival}
\end{figure}

We can estimate how long a radio source remains active using model jet ages as proxies of `lifetime data'. These data allow us to apply a survival analysis for radio sources using the Kaplan–Meier estimator \citep{Kaplan.Meier.1958a}, which was widely adopted in clinical oncology, epidemiology and actuarial science (see \citealp{Stalpers.Kaplan.2018a} for a historical review), and later applied in astronomy \citep[\eg][]{Feigelson.Nelson.1985a, Isobe.Feigelson.Nelson.1986a}.

For remnant sources, their jet ages are taken to correspond to `death events' in our survival analysis. For active sources, their jet ages are lower limits to the jet lifetime, since the jet is still on at the time of observation. 
In the survival analysis terminology, active radio sources are treated as `right-censored data', since they do not correspond to an event (here meaning a jet switching off) with a definite timestamp.

The Kaplan–Meier survival curve is calculated as
\begin{equation}
    S(t) = \prod_{t_i \leq t} \left( 1 - \frac{d_i}{n_i}\right),
\end{equation}
where $t_i$ is an event time (in our case, the age of the $i$-th remnant source), $d_i$ is the number of events at time $t_i$, and $n_i$ is the number of radio sources with ages greater than or equal to $t_i$.
$S(t)$ drops from one to zero in the range of ages of a given sample, with each step corresponding to an event (\ie finding a remnant source of that age).

Figure~\ref{fig:survival} shows the survival curve for our sample of radio sources. 
$S(t)$ is steeper at larger jet ages, which could reflect the radio size limitations of our sample. 
A caveat in interpreting this analysis at face value is that, owing to the rapid decline in radio surface brightness after the jet is switched off, the remnant population considered here is slightly biased toward higher jet powers than the active population (see Fig.~\ref{fig:PDalpha}). Once a lower flux limit is applied one may expect the observed survival curve to become slightly steeper. 
We define the characteristic jet lifetime as the age at which the survival probability reaches 50\%, which in our sample is $30$~Myr. This is in rough agreement with the typical age of the active phase estimated from radio spectral fitting by \citet{Parma2007}.
For comparison, Fig.~\ref{fig:survival} shows the survival curve obtained by integrating the intrinsic lifetime ($t$) distribution
$p(t) \propto t^{-0.97\pm0.12}$ inferred by
\citet{Quici.etal.2025a} from remnant radio galaxies. The shaded region reflects the uncertainty in their power-law
exponent. Despite the different sample selections and methods, the two curves show an overall agreement. 

\begin{figure}[tb]
  \centering
  \includegraphics[width=\columnwidth, trim=38 20 40 0, ]{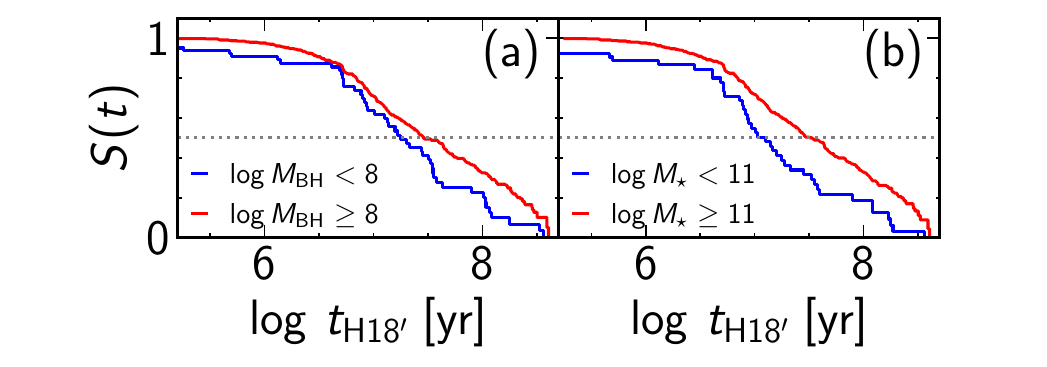}
  \caption{
  As Fig.~\ref{fig:survival}, but splitting our sample into two bins of (a) black hole mass and (b) stellar mass (in units of M$_\odot$).
  }
  \label{fig:survival-M}
\end{figure}

Figure~\ref{fig:survival-M} shows our survival curve split into bins of low and high (a) black hole mass and (b) stellar mass. It is evident that sources with smaller black hole and stellar masses are characterized by slightly steeper survival curves, implying that the jet duration in lower-mass galaxies is shorter than in more massive galaxies. The characteristic lifetimes of radio sources at lower stellar and black hole masses are $10$ and $20$~Myr, respectively. 

In conclusion, we have found that the jet lifetime is expected to be short for the majority of sources and is systematically shorter in less massive systems. More massive galaxies can sustain jet activity over a longer time, with the possibility of recurrent jet episodes in the most massive systems. 
This is consistent with previous studies of radio AGN duty cycles, which find that active phases last $10^6$--$10^8$~yr and increase with stellar mass \citep{Shabala.etal.2008a, Turner.Shabala.2015a, Sabater2019}.
These results are also consistent with the broader picture of AGN activity cycles, which span a wide range of timescales from $10^4$--$10^5$~yr from optical data to $10^7$--$10^8$~yr from radio maps and spectra \citep{Morganti.2017a}.

\section{Summary}
\label{sec:summary}

We compare 484 compact and 240 extended radio galaxies using a flux- and volume-limited ($z \leq 0.1$) sample of 724 radio sources. All objects have a counterpart host galaxy in the SDSS DR7 spectroscopic catalogue. We classify radio sources into compact and extended based on the ratio of their radio to optical sizes, with extended being radio sources larger than their host galaxy. 
We use the physically-motivated classes of optically active (OPARGs) and optically inactive radio galaxies (OPIRGs) to identify objects with different underlying accretion physics. Throughout our analysis, we keep only OPIRGs, which are systems with low radiative and high mechanical efficiency.

Radio data come from the ROGUE I and II catalogues, which compile 1.4-GHz luminosities from FIRST and/or NVSS for radio sources with and without a radio core. ROGUE I and II also provide by-eye radio morphological classifications, as well as sizes for the radio emission.
We match our sample to VLASS and LoTSS, obtaining 3.0 GHz and 150 MHz radio core luminosities and spectral indices for the majority of our objects. Using these multifrequency radio data and the ROGUE I and II morphological classifications, we classify our sample into different radio evolutionary stages: active, remnant and restarted sources. In order to focus only on a single radio jet episode, we exclude restarted sources from our analysis. 

In order to estimate the ages of our radio sources, we construct a suite of models based on the semi-analytical theoretical code by \citet{Hardcastle.2018b}. Such models were developed for powerful FR~II radio jets, thus they serve as rough guides to describe the evolution of radio sources in our sample.
We run models spanning a range of jet powers in order to cover the observed 
radio luminosity versus the total radio size plane (the $P$--$D$ diagram).
One set of models is built for active sources assuming constant jet powers, and another set for remnants assuming a constant jet power up to different jet switch-off ages. 

Our main findings are as follows.

\begin{enumerate}

\item The ratio of the number of extended to that of compact radio sources is $ < 1$ and it is independent of the host galaxy stellar mass. It is also sensitive to the sample selection, which shows the importance of taking into account radio flux limits for the census of compact and extended radio sources.

\item Most compact radio sources do not become extended. The expected proportion of extended to compact radio sources is given by the quotient of their radio activity timespan, \ie $f_t \equiv \langle t_\mathrm{ext} \rangle/\langle t_\mathrm{com}\rangle$. This quotient is around $f_t \sim 30$ at all host galaxy stellar mass bins considered. 
This implies that only one radio compact source out of about 50 becomes extended.
This result is affected by radio surface brightness limitations, which selects against large low-luminosity sources. In our study, this is partially mitigated by the inclusion of NVSS data, which decreases by five-fold the size limitation at a given radio luminosity in comparison to FIRST.

\item In spite of the large discrepancy between the expected and the observed proportion of extended to compact radio sources under the assumption that all compacts become extended, we find no significant differences between their host galaxy properties. Previously reported differences \citep[\eg][]{Miraghaei.Best.2017a} considered radio sources in different accretion modes, which we mitigated by removing OPARGs from our sample. The only difference we find is that the dust attenuation in compact sources is slightly larger (at most $\sim 0.15$~mag in the lowest stellar mass bin considered in this work). This might suggest that the ISM of their host galaxy is more dense and may slow down the growth of jets or that extended radio jets remove or heat the ISM in their host galaxies, but no firm conclusions can be drawn from such small differences. Instead, most compact radio sources could be generated by short energy injections such as can occur in stellar tidal disruption events \citep{vanVelzen.Kording.Falcke.2011a, Kelley.Tchekhovskoy.Narayan.2014a, Readhead.etal.2024a, Sullivan.etal.2024a, KunertBajraszewska.etal.2025a, Tripto.Krolik.Piran.2026a}.

\item The proportion of active radio sources (considering the total number to be remnant and active sources) decreases with jet ages and radio sizes, which is also in agreement with the statement that many compact radio sources do not become extended. At larger stellar masses, we see this fraction rise, which may be a hint that many large sources in high-mass galaxies are restarted jets.
From our survival analysis based on remnant and active source ages, we estimate a characteristic age for our local radio galaxy sample to be 30~Myr (and 10~Myr for radio sources in low mass galaxies).

\end{enumerate}

Note that this study is limited to sources with redshifts smaller than 0.1. Conclusions might differ if considering more luminous radio sources found at higher redshifts.

\begin{acknowledgements}
We thank the referee for a very interesting and detailed report.
This work was done within the framework of the research project no.\ 2021/43/B/ST9/03246 financed by the National Science Centre/Narodowe Centrum Nauki. 
AW was supported by the GACR grant 21-13491X.
NVA acknowledges support of Conselho Nacional de Desenvolvimento Cient\'{\i}fico e Tecnol\'{o}gico (CNPq). This study was financed in part by the Coordena\c{c}\~{a}o de Aperfei\c{c}oamento de Pessoal de N\'{\i}vel Superior - Brasil (CAPES) -- Finance Code 001.
Funding for the creation and distribution of the SDSS Archive has been provided by the Alfred P. Sloan Foundation, the Participating Institutions, the National Aeronautics and Space Administration, the National Science Foundation, the U.S. Department of Energy, the Japanese Monbukagakusho, and the Max Planck Society. The SDSS Web site is \url{http://www.sdss.org/}.
The Participating Institutions are The University of Chicago, Fermilab, the Institute for Advanced Study, the Japan Participation Group, The Johns Hopkins University, the Max-Planck-Institute for Astronomy (MPIA), the Max-Planck-Institute for Astrophysics (MPA), New Mexico State University, Princeton University, the United States Naval Observatory, and the University of Washington.
This research made use of Astropy,\footnote{Astropy Python package: \url{http://www.astropy.org}} a community-developed core Python package for Astronomy \citep{AstropyCollaboration.etal.2013a, AstropyCollaboration.etal.2018a, AstropyCollaboration.etal.2022a}.

\end{acknowledgements}

\bibliographystyle{aa}
\bibliography{references}

\end{document}